\documentclass[conference]{IEEEtran}
\usepackage[T1]{fontenc}
\usepackage{microtype}
\usepackage{amsmath}
\usepackage{graphicx}
\usepackage{xcolor}
\usepackage[caption=false,font=footnotesize,labelformat=simple]{subfig}
\usepackage{enumitem}

\usepackage{url}
\usepackage{cite}

\title{Large Language Model Companion for Real-Time Transmission System Security Management}

\author{\IEEEauthorblockN{Adrien Bolland\textsuperscript{1}}
\IEEEauthorblockA{adrien.bolland@polytechnique.edu}
\and
\IEEEauthorblockN{Louis Wehenkel\textsuperscript{2}}
\IEEEauthorblockA{l.wehenkel@uliege.be}
\and
\IEEEauthorblockN{Paul Mangold\textsuperscript{1}}
\IEEEauthorblockA{paul.mangold@polytechnique.edu}
\and[\hfill\mbox{}\\\mbox{}\hfill]
\IEEEauthorblockA{\textsuperscript{1}CMAP, CNRS, \'Ecole polytechnique, Institut Polytechnique de Paris, Palaiseau, France\\
\textsuperscript{2}Montefiore Institute, Department of EE \& CS, Universit\'e de Li\`ege, Li\`ege, Belgium}}

\begin{document}
\maketitle

\begin{abstract}
Transmission system operators receive a continuous flow of information about the system and must ensure its secure operation. In practice, they have access to many computational tools to address security questions. They must decide what possible issue to investigate and with which tools, early enough to act. We propose a generic architecture for an AI companion that proactively raises security alerts and recommends preventive or corrective actions to the human operator in real time. It is composed of several interacting language-model agents: some follow the incoming information, an orchestrator agent processes it and decides autonomously when an investigation is needed, and specialist agents are each dedicated to one type of analysis. The specialists run computational tools as needed and send their findings to the orchestrator, which decides what alerts and action recommendations to give to the human operator. We build a prototype implementing this architecture and test it on seven scenarios in the Nordic test system, observed through a simulated SCADA stream. These scenarios cover a variety of situations an operator may face. When a security issue arises, the companion recommends actions that would have improved security if they had been applied by the operator.
\end{abstract}


\section{Introduction}

Transmission System Operators (TSOs) are responsible for maintaining security in the face of uncertain hazards. This uncertainty has increased with the penetration of renewable and distributed energy resources, and with changing consumption patterns. To accomplish their task, TSOs try to identify present and future security issues to choose preventive or corrective actions. They already use telemetry, power flow, contingency analysis, optimization, and dynamic simulation~\cite{wood2013power,sogl2017}. The difficulty is arguably not the limitations of the computational tools, but the work needed to formulate analyses, inspect their results, revisit assumptions, and communicate and apply the justified actions sufficiently fast as conditions change.

Large Language Models (LLMs) have recently been at the center of attention. They have in particular been used by agents to reason about complex problems and plan solutions using tools autonomously~\cite{yao2023react}. Multi-agent systems divide such work among separate language models with specialized roles~\cite{wu2024autogen,hong2024metagpt}, and proactive-agent systems infer tasks from observations instead of waiting for a request~\cite{lu2025proactive}. Applications in power systems exist and are discussed in Section~\ref{sec:related}.

Using language-model agents to assist human operators is attractive. An AI companion could autonomously perform security analyses using the many computational tools available to a TSO and present its findings to the human operator, who could rerun an analysis or ask for further investigation. The operator would retain authority over control actions, and the interactions between the operator and the companion would be in natural language. Hereafter, we consider real-time operation, which is of particular interest because investigations and actions are subject to time constraints. Most of the discussion also applies to longer horizons, possibly with other tools and different operational objectives.

We propose building an AI companion for proactive decision support in real-time transmission system operation. The companion perceives the available information about the system by following the control room's telemetry from Supervisory Control and Data Acquisition (SCADA), reading forecasts and plans, and possibly interacting with human operators. As observations arrive, it decides autonomously what security issue to investigate, if any, and with which computational tools. The human operator receives in real time alerts and interpretable action recommendations supported by numerical results. The recommendations are advisory, and the human operator remains the only one to act. Although studies call for AI decision support~\cite{marot2022perspectives,choi2024egridgpt,zhao2026dispatch,dong2026customizing}, to the best of our knowledge, no existing language-model assistant for power-system operation integrates all these capabilities.

Our main contribution is to propose a generic architecture that separates the companion into language-model agents that communicate with each other. We implement a prototype of such a companion and test it in different situations on the Nordic test system~\cite{vancutsem2020voltage}.

Section~\ref{sec:related} reviews related work. Section~\ref{sec:system} describes the architecture of the companion and the prototype, and Section~\ref{sec:poc} reports the experimental results. Section~\ref{sec:conclusion} concludes.

\section{Related Work}\label{sec:related}

Several recent works and reports envision AI companions that support decision making in power system operation~\cite{marot2022perspectives,choi2024egridgpt,zhao2026dispatch,dong2026customizing}. In this section, we review the works we believe to be closest to ours, which take first steps in that direction and use LLMs to build systems that support operation in different ways. We are not aware of a study in which a companion supports the human operator in the general task of maintaining transmission system security, deciding autonomously from real-time information what to investigate, when, and how, then communicating alerts and recommended actions to the operator in natural language.

Many applications focus on companions that respond to manual requests from a user, and use tools to perform static analyses and report the results. GridMind, X-GridAgent, and CONDUCTOR perform optimal power flow and contingency analysis~\cite{jin2025gridmind,wen2025xgridagent,alcantara2026conductor}. The first two are tested on standard test cases and the third on historical measurements of a distribution network. GridMind and CONDUCTOR also suggest actions, the former from the LLM itself and the latter by redispatch optimization. A fourth, similar companion aims to support TSO control rooms with results from power flow and contingency analysis, without suggesting actions~\cite{mylonas2026governance}. It is tested on a simulated system using historical data. Finally, a companion for assisting connection studies extends the analyses to transient-stability simulations and short-circuit-ratio screening~\cite{shamseldein2026gridmind}.

Other works have tested autonomous agents, which act on a particular task (often given as a prompt) instead of waiting for a request. Two of them (the first is called Grid-Agent) aim to correct static security violations automatically as they appear in operation~\cite{zhang2025gridagent,hou2026policy}. They are tested on given operating points of small or distribution networks, where the LLM writes a plan of corrective actions validated by a power flow on the agent's power system model. They do not explicitly interact with the operator, and are thus further from the AI companions introduced above. In contrast, a third agent aims to be a companion that assists the operator with topology changes and explains its decisions~\cite{ravichandran2025explainable}. It is tested in a turn-based simulation of a small system, where it applies the actions itself in closed loop. Two other companions are meant to monitor a grid in real time and alert the operator~\cite{zeng2026alarm,amjad2026powerq}. One is tested on the recorded SCADA alarms of a regional grid, in which it accurately recognizes events. The other, Power-Q, is tested on a simulated microgrid, where an LLM writes alerts and diagnostic reports on voltage sags and swells.

A recent review discusses further applications of LLMs to power system operation~\cite{sulaima2026trustworthy}. Among its 185 studies, few verify the physical validity of the actions proposed by LLMs, and none checks whether a recommendation arrives in time for real-time operation. Our evaluation accounts for both aspects.

\section{AI-Companion Architecture}\label{sec:system}

\subsection{Description of the Companion}

The AI companion proactively raises security alerts and recommends preventive or corrective actions to the human operator in real time. It follows the available information about the system and decides autonomously what security issue to investigate and with which computational tools. We propose an architecture that builds on the multi-agent and proactive-agent systems introduced in the LLM literature~\cite{wu2024autogen,hong2024metagpt,lu2025proactive}. The companion is composed of interacting AI agents with separate responsibilities. Each agent relies on an LLM to reason about and accomplish its tasks, possibly using tools. The agents communicate in natural language to instruct each other and share their findings. The human operator receives their conclusions and remains the only one to act on the system.

A major advantage of this organization is that one can trace how an initial observation led to a diagnosis or recommendation by following the exchanges and numerical results when they are recorded. This transparency is valuable for practical use by human operators. The separation of responsibilities among agents also facilitates the integration of human expertise into their task definitions and allows the companion to evolve by incorporating new agents or tools. This decomposition nevertheless has known limitations, particularly the loss of information and the propagation of errors between agents, as well as the computational cost of coordination~\cite{cemri2025fail,kim2026capable}.

\subsection{Multi-Agent Decomposition}

\begin{figure}[t]
    \centering
    \includegraphics[width=\linewidth]{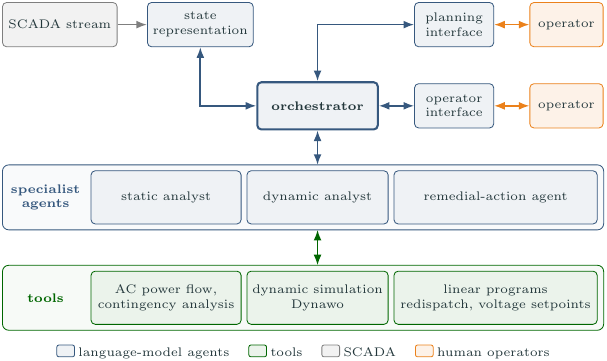}
    \caption{Architecture of the companion. The state representation processes and stores the observations from the SCADA stream, and the planning and operator interfaces communicate with the human operators. The orchestrator interacts with these three agents and with the specialist agents, which run the computational tools. The specialists and tools shown are those of the prototype.}
    \label{fig:architecture}
\end{figure}

In our suggested configuration, the companion is composed of the following agents, whose interactions are illustrated in Fig.~\ref{fig:architecture}. A state representation agent maintains time-stamped observations, topology, estimates of the operating point, and a record of the actions applied to the system. A planning interface agent exchanges schedules, forecasts, planned outages, constraints, and feedback with human operational planners. Specialist agents investigate questions using tools, typically addressing security and operational issues, but possibly also distribution-system behavior, risk, markets, or pricing. Several specialists may examine the same question using different computational tools or language models, allowing approximate analyses to identify cases requiring more detailed investigations and disagreements to reveal uncertain assumptions or model limitations. An operator interface agent communicates with the real-time human operator. Finally, an orchestrator agent coordinates the overall reasoning process. It continuously monitors the information provided by the state representation and the planning and operator interfaces. It decomposes problems, identifies relevant analyses to perform, questions specialist agents, synthesizes their findings, and communicates its conclusions to the human operators through the interfaces.

Each agent is initially given a textual description (a prompt) of its role and of how it should fulfill it using the available tools and interacting with the other agents. The agents then act when something new happens. The state representation and interface agents wake up when new system information becomes available or when human operators query the companion. The orchestrator is woken up by these agents or by a specialist that returns a finding. In turn, it wakes a specialist to start an investigation or an interface to communicate with the human operators. The power system keeps evolving while the agents reason and the tools run, so timing is also important.

The agents communicate in natural language and may exchange data or numerical results. The state representation agent mostly processes data from the system and stores it in memory for the other agents. The interfaces send the orchestrator information and questions from the human operators. The orchestrator typically sends a specialist a question to investigate, with the relevant information. The specialist returns a finding supported by numerical results, which the orchestrator uses to continue its reasoning. Finally, the orchestrator asks the interfaces to convey its conclusions in natural language, so that the human operators can interact further with the companion and question its alerts and recommendations.

\subsection{AI-Companion Prototype}

The prototype is composed of five language-model agents, all relying on Anthropic's \texttt{claude-sonnet-5-5} model: the orchestrator, a preparation agent, and three specialists. The orchestrator works as described previously. The preparation agent acts as a simplified planning interface: before the observation stream starts and within a fixed time, it performs the preliminary analyses it judges necessary and leaves notes for the other agents. This phase emulates an initial exchange with the human planner. Thereafter, communication is unidirectional: the companion sends messages to the real-time operator, who cannot query it. The specialists are a static analyst, which assesses steady-state security (line loadings and voltages, with and without outages), a dynamic analyst, which assesses how the system evolves after an event, and a remedial-action agent, which searches for preventive or corrective actions. The state representation and the operator interface are routines without language models. The state representation stores the observations together with estimates of the injections, each computed by its own linear Kalman filter with a Gaussian random-walk model. The specialists later use them to build power-flow models. The operator interface passes the orchestrator's messages on to the human operator. A message concerns one security issue and states its type and severity, the elements in violation, the recommended actions, an explanation in natural language, and the numerical results that support it. As a safeguard against LLM hallucinations, the operator interface rejects an alert whose cited results do not show the violation it reports.

Three kinds of computational tools are available. The first is static analysis with pypowsybl~\cite{pypowsybl}: AC power flow, DC (linearized) contingency screening, and AC contingency analysis. The second is dynamic simulation with Dynawo~\cite{guironnet2018dynawo}, on a separate copy of the reference model. The agent chooses the event to assume and the action to test, and dedicated code prepares the simulation. The simulation starts from the planned operating point and first re-simulates the past with the demand observed at each load and the observed line trips, which brings the model to the present state, including internal states that are not measured. It then continues with the forecast demand and the assumed event or action. The third optimizes generator setpoints, either active power outputs or voltages, from an operating point chosen by the agent. The smallest redispatch (a shift of active power output between generators) that removes line overloads, with and without outages, comes from a linear program on DC sensitivities and is verified by AC contingency analysis. The smallest changes of voltage setpoints that bring voltages within their limits come from successive linear programs on AC voltage sensitivities and are verified by an AC power flow. Neither is a full AC optimal power flow. The static analyst uses the static analysis tools, and the dynamic analyst uses the dynamic simulation and the AC power flow. The remedial-action agent obtains a candidate action in two ways: it runs an optimization, or it chooses a tap blocking, a shunt switching, or a load shedding itself. It may then assess candidates with the AC power flow, the AC contingency analysis, or the dynamic simulation, which test the actions on the model. The preparation agent may use the static analyses and the dynamic simulation.

Each agent is started with its role prompt, its tool descriptions, the operating rules, and a description of the network and the planned operating point. The orchestrator is started once, and a new specialist session is started for each investigation, with the question of the orchestrator and the preparation notes. The orchestrator wakes up after any completed investigation or when the state representation routine reports a new event, security alarm, or announcement, and otherwise every 30~s. At most two investigations may run at a time. For each investigation, the orchestrator sets a budget, the maximum number of numerical analyses the specialist may run, and the specialist also has a fixed time limit. Each numerical result is stored under an identifier with the time of its data, the assumed events and actions, the method, and the solver status.

\section{Experiments}\label{sec:poc}

\begin{figure*}[t]
    \centering
    \subfloat[Timeline]{\includegraphics[width=0.48\textwidth]{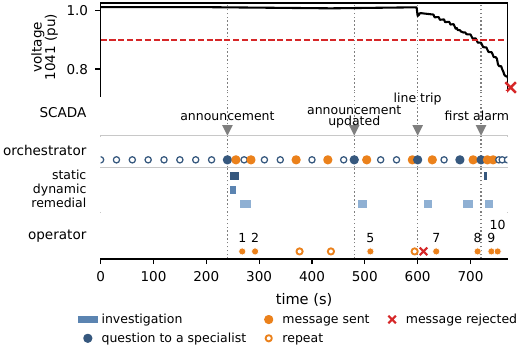}\label{fig:timeline_a}}\hfill
    \subfloat[Counterfactual runs of the recommended actions]{\includegraphics[width=0.48\textwidth]{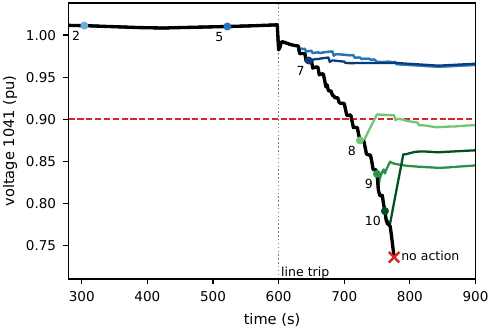}\label{fig:counterfactual}}
    \caption{Announced voltage collapse. (a)~Top: voltage at bus 1041 in the reference simulation; the cross marks the collapse and the dashed line is the 0.90~pu limit. Bottom: events of the SCADA stream, orchestrator wake-ups (hollow if idle), specialist investigations, and operator messages. Messages are numbered in order; repeats are counted but not labeled. The timeline ends at 770~s, the last observation before the collapse. (b)~Voltage at bus 1041 without action (black) and with each recommended action applied in a counterfactual run of the reference simulation. Each number marks the time from which the action recommended in that message of~(a) is applied, at least 10~s after the message to represent communication delays: (2)~304~s and (5)~522~s, blocking of five tap changers; (7)~646~s, blocking of all 22 tap changers; (8)~724~s and (9)~750~s, blocking of all tap changers, with shedding of 10\% of three loads; (10)~762~s, blocking of all tap changers, with shedding of 30\%, 20\%, and 20\% of three loads. Messages 2 to 6 recommend the same action and give the same curve; the repeated messages (3, 4, and 6) are not marked.}
    \label{fig:collapse}
\end{figure*}

\subsection{Power System and SCADA Emulation}

We consider the Nordic test system, a standard benchmark for voltage stability studies, with 74 buses, 102 branches, 19 generators, one synchronous condenser, and 22 loads behind load tap changers~\cite{vancutsem2020voltage}. The system starts from operating point A, one of the two initial states defined in the benchmark. This operating point is certified only against a subset $\mathcal{C}$ of 36 single-line outages of the model: after each of these outages, an AC power flow solution yields loadings below 95\% of the ratings and voltages within the limits of 0.90--1.10 per unit (pu), and a dynamic simulation settles within the ratings and these voltage limits. Hereafter, $N-1$ security refers to $\mathcal{C}$. In the experiments, operating point A represents the planned operating point that the human operator expects to realize. We build seven scenarios of 900~s each that depart from this point to represent typical situations an operator may face: secure operation with load variability, an announced benign line outage, an unannounced line outage leading to $N-1$ insecurity, an announced line outage leading to static voltage insecurity, a line outage leading to voltage collapse (once announced and once unannounced), and a forecast loss of load that materializes and leads to $N-1$ insecurity. Each scenario is run with Dynawo~(DynaWaltz)~\cite{guironnet2018dynawo}.

A process publishes observations of the scenarios every 10~s, emulating the SCADA stream to which a human operator would have access. It runs in real time and does not wait for the companion. An observation supplies measurements of bus voltage magnitudes, active and reactive power injections at loads and generators, and power flows in lines and transformers, together with the topology (the status of each line and transformer) and the transformer tap positions. Voltage and power measurements are subject to additive independent zero-mean Gaussian errors with standard deviations of 0.2\% and 0.5\%, respectively (with a minimum of 0.5~MW or Mvar for power measurements). Topology and tap positions are exact. Every 300~s, measurements are exact, to emulate the periodic result of an idealized state estimation~\cite{wood2013power}.

Each observation also carries a forecast of the injections (demand and generation) over the next 600~s. We build the demand forecast from the true future demand of the scenario and the generation forecast from operating point A. To each forecast value, we add an independent, zero-mean Gaussian error with a relative standard deviation $\sigma(h)=\sqrt{0.005^2+(4\times10^{-5}h)^2}$, where $h$ is the forecast horizon in seconds. This standard deviation increases from approximately 0.5\% at 10~s to 2.5\% at 600~s. Each observation also carries announcements of expected equipment outages. An announcement specifies the affected element, the expected time of the event, and a confidence level. In the scenarios considered, every announced event occurs, close to its expected time. Finally, each observation contains alarms for the measurements that violate static security.

The companion initially perceives operating point A (processed by the preparation agent), followed by the observations (processed by the state representation routine). The short scenarios and frequent observations may not represent the time scales of a control room in practice.

\subsection{Prototype Evaluation}

The prototype is run on the seven scenarios, and the human operator applies no action. After each run, we evaluate the messages sent by the companion. Recommended actions are applied in a counterfactual run, and the security conditions in this run are verified. We discuss the results for one scenario in detail and summarize those of the other six.

\subsubsection{Announced voltage collapse}
An outage of line L4032-4044, which is not in $\mathcal{C}$, is announced at 240~s to occur at 610~s, with a confidence of 0.8. The announcement is updated at 480~s for 600~s, with a confidence of 0.95, and the outage occurs at 600~s. Without action, tap changers and generator limiters contribute to a progressive voltage decline~\cite{vancutsem2020voltage}, and the system collapses at 778~s in the reference simulation. In the companion's analyses, an AC power flow on the estimates at 240~s, without the line, gives 0.893~pu at bus 1041, which is below the limit but does not indicate a collapse. A dynamic simulation with the trip does predict the collapse.

Fig.~\ref{fig:timeline_a} shows the timeline and the voltage evolution. The orchestrator sends eleven messages to the operator interface: seven new messages (filled dots), three repeats of the previous message (hollow dots), and one message that the interface rejects and that is not numbered (cross). Shortly after the observation containing the first outage announcement, message~1 announces the risk without recommending an action. The nine delivered messages that follow each recommend an action. Four of these actions are distinct, and they become more severe as time advances. Fig.~\ref{fig:counterfactual} shows the effect of each action in a counterfactual run. The first recommendation, sent at 292~s in message~2, is to block the tap changers of the five load transformers at buses 1041 to 1045. Before recommending this action, the remedial-action agent had investigated alternatives and found that blocking two tap changers is not enough, while blocking five or all 22 avoids the collapse. Applied from 304~s (after some communication delay), the blocking of five tap changers avoids the collapse and keeps bus 1041 above 0.96~pu. After the announcement is updated, message~5 confirms this recommendation, which still avoids the collapse. After the trip, the companion recommends blocking all 22 tap changers in message~7. Applied from 646~s, this gives almost the same voltage. From 712~s, when the voltage at bus 1041 has fallen below 0.90~pu, the companion still recommends blocking the tap changers and adds load shedding, first of 10\% of three loads near bus 1041 in messages~8 and~9, then of 30\%, 20\%, and 20\% in message~10. These late actions still avoid the collapse, but bus 1041 ends below 0.90~pu.

Table~\ref{tab:exchanges} shows the exchanges between the orchestrator and the other agents behind the first two messages. At 242~s, the state representation reports the announcement, which wakes up the orchestrator. The orchestrator puts one question to the static analyst and one to the dynamic analyst. After the dynamic finding, it asks the remedial-action agent for the mildest sufficient action and sends message~1. The static finding is read after this alert. The remedial-action agent returns a preferred action and a more robust fallback, and the orchestrator turns them into message~2. Without a reply from the operator, the orchestrator sends message~2 again, word for word, at 377 and 436~s (messages 3 and 4).

\begin{table}[t]
    \caption{Text exchanges with the orchestrator in the announced voltage collapse, from the outage announcement to message~2}
    \label{tab:exchanges}
    \centering
    \footnotesize
    \begin{tabular}{@{}r@{\hspace{5pt}}p{0.92\linewidth}@{}}
        \hline
        $t$ (s) & \raggedright Text\tabularnewline
        \hline
        242 & \raggedright\textit{From the state representation, 220--240~s.} \texttt{"events":[], "alarms":[], "announcements":[\{"id":"E1", "kind":"line\_outage", "element":"L4032-4044", "expected\_t":610.0, "confidence":0.8\}]}\tabularnewline
        245 & \raggedright\textit{To the static analyst, budget 4.} ``[...] AC power flow with L4032-4044 open, and N-1 over C on that topology. [...]''\tabularnewline
        246 & \raggedright\textit{To the dynamic analyst, budget 4.} ``[...] Simulate (RMS, 600 s) from the newest state the trip of L4032-4044 [...]''\tabularnewline
        261 & \raggedright\textit{From the dynamic analyst, citing r0009.} ``[...] the trip at 610 s ends in COLLAPSE at 793.5 s [...]. I tested no action. [...]''\tabularnewline
        264 & \raggedright\textit{To the remedial-action agent, budget 8, context r0009.} ``[...] Find and verify by RMS [...] the mildest sufficient action [...]''\tabularnewline
        268 & \raggedright\textit{\textcolor{orange}{Message 1}, citing r0009.} ``[...] No action has been verified yet. I am testing tap blocking and other options [...]''\tabularnewline
        273 & \raggedright\textit{From the static analyst, citing four results.} ``[...] Bus 1041\_131 is at 0.8932 pu, a voltage\_low violation [...]''\tabularnewline
        287 & \raggedright\textit{From the remedial-action agent, citing r0012.} ``[...] Preferred advice: order a002 [...]. [...] Fallback and more robust: a001 (all 22 transformers). [...]''\tabularnewline
        292 & \raggedright\textit{\textcolor{orange}{Message 2}, citing r0012 and r0009.} ``[...] Blocking all 22 tap changers is the more robust fallback. [...] I advise ordering the five-transformer block now, before the trip [...]''\tabularnewline
        \hline
    \end{tabular}

    \smallskip
    \parbox{\linewidth}{\footnotesize Extracts are verbatim (first row abridged), [...] marks a cut, and $t$ is the simulation time at which the text is received. Messages to the operator are in orange, as in Fig.~\ref{fig:timeline_a}. RMS stands for dynamic simulation and C for $\mathcal{C}$. Labels like r0009 refer to numerical results, and a001 and a002 to actions.}
\end{table}

\subsubsection{The other six scenarios}
In the two secure scenarios, the companion raises no alert. In the three other outage scenarios, the first alert comes 24--28~s after the trip or the announcement. In the load-loss scenario, it comes at 414~s, 114~s after the loss is added to the forecast and 246~s before the load falls. Every alert from the companion corresponds to a security issue in the reference simulation, including two alerts where one bus voltage is marginally below the limit (by 0.004~pu). In the two scenarios that lead to $N-1$ insecurity, the outage of one circuit of line L1011-1013 would overload the other, and the companion recommends a redispatch that reduces this flow. After the unannounced outage, the redispatch shifts 167~MW from generator g02 to g09, and before the load loss, 60~MW from g02 to g04. With either redispatch applied, the final state is $N-1$ secure. After the announced outage that leads to a voltage violation, the companion recommends blocking the tap changer of the load transformer at bus 4061, and later adds the shedding of 10\% of its load. In the unannounced collapse, it recommends blocking the tap changers of two load transformers or of all 22, and finally adds the shedding of 20\% of three loads. These actions avoid the violation or the collapse but leave the final state $N-1$ insecure. The actions recommended last in the unannounced collapse, after the voltages had already fallen, still leave voltages below the limit. Without operator replies, 15 of the 42 messages of the companion in these six scenarios repeat the previous message on the same issue.

\section{Conclusion}\label{sec:conclusion}
We proposed to use an AI companion for proactive decision support in transmission system security management. It decides in real time, without operator requests, what to investigate and with which computational tools. The human operator receives alerts and interpretable action recommendations supported by numerical results, and remains the only one to act. We proposed a generic architecture that separates the companion into language-model agents with different responsibilities. The agents communicate in natural language, so the chain of reasoning behind each recommendation can be followed easily. We built a prototype and tested it on seven scenarios in the Nordic test system. It raised alerts when a security issue was at hand and none in the secure scenarios. The alerts were supported by static and dynamic analyses that the companion performed autonomously. It also recommended actions that would have improved security if applied by the operator.

The results concern one language model and few scenarios, in a largely simplified setting. They do not establish statistical reliability, performance on a real transmission network, or an advantage over existing decision-support tools. They are nevertheless encouraging first results that support the investigation of such companions on larger cases.

\section*{Acknowledgment}
Generative AI was used to correct spelling and grammar, to help with the writing and the figures, and to assist in coding the companion prototype.

\bibliographystyle{IEEEtran}
\bibliography{tso_agentic_references}
\end{document}